# A universal model for quasiparticle electronic structure

Si-Yu Wang[1,2], Xin-Gao Gong[1,2] & Ji-Hui Yang[1,2,*]

[1]Key Laboratory of Computational Physical Sciences (Ministry of Education), State Key Laboratory of Surface Physics, Department of Physics, Fudan University, Shanghai 200433, China

[2]Hefei National Laboratory, Hefei 230088, China

* Correspondence to Ji-Hui Yang, jhyang04@fudan.edu.cn

## Abstract

Universal machine-learning models are extending the reach of density functional theory (DFT) across chemical space, yet they inherit the limitations of the underlying exchange–correlation approximations. Even a perfect reproduction of semilocal DFT can yield inaccurate band gaps and carrier effective masses, or misclassify semiconductors as metals. The GW approximation offers a more accurate description of quasiparticle electronic structure through a nonlocal, energy-dependent self-energy. Extending this accuracy across chemical space, however, requires a transferable description of how the self-energy varies with the electronic structure and dielectric response of each crystal. Here we show that a single model, UniQSENet, can learn this many-body operator in real space across chemically diverse crystals. We develop a two-stage learning strategy that incorporates the one-particle density matrix to capture nonlocal electronic information and refines the learned self-energy through a static correction jointly constrained by real-space GW self-energies and quasiparticle energies. Together, these advances reduce the mean absolute error in semiconductor band gaps by approximately 60% relative to the baseline model. The learned representations and electronic wavefunctions jointly guide a low-rank adaptive quadrature that accelerates six-dimensional integration without material-specific tuning. We construct a dataset of one-shot GW self-energies for 17,169 three-dimensional crystals spanning 64 elements. Across 1,062 unseen crystals, UniQSENet achieves a median relative Frobenius error of 1.44% for GW self-energies and a mean absolute error of 81.2 meV for quasiparticle energies. For the 363 crystals identified as semiconductors by semilocal DFT, the mean absolute band-gap error is 112.3 meV. The model also accurately captures quasiparticle renormalization factors and carrier effective masses. UniQSENet delivers GW-level quasiparticle electronic structure at a computational cost comparable to that of semilocal DFT, with typical band structure calculations completed in minutes on a single GPU. Without retraining, UniQSENet generalizes to complex crystals with unit cells far larger than those encountered during training, bringing predicted band gaps closer to measured optical energies. Screening more than 24,000 non-magnetic materials classified as metals in the Materials Project, we identify 200 candidate semiconductors overlooked by semilocal DFT, with predicted quasiparticle gaps of at least 0.10 eV. Independent first-principles GW calculations confirm band separation at the predicted band-edge wavevectors in 44 of 47 candidates outside the training sets. Our work extends universal electronic structure modelling beyond DFT, bringing many-body quasiparticle calculations within reach of large-scale materials discovery.

## Introduction

Density functional theory (DFT) is widely used to predict the electronic properties of materials.[1,2] The nearsightedness of electronic matter[3,4] allows machine-learning models trained on small systems to predict the electronic structure of much larger ones.[5–7] Universal models now predict charge densities and Kohn–Sham Hamiltonians across a broad range of chemical compositions and crystal structures without material-specific retraining.[8–11]

The accuracy of these models is constrained by the underlying exchange–correlation approximation.[12,13] Semilocal DFT can underestimate band gaps and even misclassify semiconductors as metals.[14–16] These errors have consequences for predictions of optical absorption and charge transport. The GW approximation describes quasiparticle excitations through a nonlocal, energy-dependent self-energy.[17–19] Calculating the screened Coulomb interaction, however, makes first-principles GW calculations costly for large unit cells and extensive materials searches.

To overcome this computational bottleneck, machine-learning models have been developed to predict state-specific GW corrections across different materials.[20–22] Such scalar corrections, however, provide no direct access to the energy dependence or off-diagonal matrix elements of the self-energy. Recent efforts have extended machine learning to effective quasiparticle Hamiltonians[23] and off-diagonal self-energy matrix elements using gauge-equivariant representations of Bloch states.[24] A related approach predicts momentum-resolved self-energy matrices across two-dimensional semiconductors.[25] In our previous work, we introduced QSENet, which learns the dynamical GW self-energy directly in real space from local atomic environments.[26] By exploiting the spatial decay of the self-energy, models trained on small-cell configurations of individual materials successfully generalized to much larger and more complex structures, including amorphous solids and twisted bilayers.

However, transferability across system sizes does not necessarily imply transferability across chemical space. In GW, the one-particle Green’s function G and the screened Coulomb interaction W encode the electronic structure and dielectric response of the crystal.[17–19] The spatial decay of G depends on the electronic structure of the solid.[27] A short-ranged self-energy couples nearby points,[28] but the strength of that coupling can depend on the surrounding crystal. Differences in screening can therefore give rise to distinct self-energies in similar local environments.[29] Conversely, the same self-energy can yield markedly different matrix elements for states with different orbital characters and relative phases. Learning the self-energy before projection allows us to model how the operator varies across crystals and to evaluate how it acts on the electronic states of each crystal.

Here we introduce UniQSENet, a single model of the dynamical GW self-energy for chemically diverse crystals. We use the occupied one-particle density matrix to describe electronic coherence between spatial points and refine the operator under joint supervision from real-space GW self-energies and quasiparticle energies. The learned features also guide the integration needed to project the operator onto electronic states. Using one-shot GW data for 17,169 three-dimensional crystals spanning 64 elements, we test the model on quasiparticle energies, band gaps and renormalization factors. We then apply it without retraining to much larger crystals and identify candidate semiconductors among materials classified as metals by semilocal DFT.

# Results

## The UniQSENet framework.

UniQSENet learns the dynamical GW self-energy across chemically diverse crystals using a single set of model parameters (Fig. 1a). A two-point kernel in real space[26] provides a common learning target across lattice geometries and wavevector meshes. A geometric criterion sets the range of the training kernel. We learn the operator in two stages and project it onto electronic states by adaptive quadrature.

A uniform $N_1 \times N_2 \times N_3$ mesh defines superlattice vectors $A_i = N_i a_i$, where $a_i$ are the primitive vectors. We set the training cutoff $r_{cut}$ to the inradius of the superlattice Wigner–Seitz cell (Fig. 1b),

$$r_{cut} = \frac{1}{2} \min_{n \in Z^3, n \neq 0} \left| \sum_{i=1}^{3} n_i A_i \right|. \tag{1}$$

This cutoff is the radius of the largest sphere inscribed in the cell. It retains the largest isotropic range of separations available within the cell without assuming how rapidly the self-energy decays in a given material. We use it to construct a dataset of one-shot GW self-energies for 17,169 three-dimensional crystals selected from MP20, spanning 64 elements and including main-group and transition-metal compounds.[30,31] For each crystal, we evaluate the real part of the self-energy at seven real frequencies from a Perdew–Burke–Ernzerhof (PBE) starting point[32] and transform it to real space. We use 15,265 crystals for training and 834 for validation. For testing, we use 1,062 held-out crystals with a common occupied reference at $\Gamma$ (Supplementary Note 2).

We learn the self-energy in two stages (Fig. 1c). First, we train an E(3)-equivariant network to predict the real part of the dynamical kernel $\Sigma(r,r';\omega)$. Learned elemental embeddings combine periodic-table properties with element-specific contributions. A shared encoder represents the local atomic environments of $r$ and $r'$. We combine these representations with the relative displacement to construct rotationally invariant pair features. The occupied one-particle density matrix supplies information about electronic coherence between the two points. A shared scalar readout combines this information with the pair features, local fields, crystal-level descriptors and energy. We enforce exchange symmetry by averaging predictions over both orderings of the points. To establish a common energy reference, we measure $\omega$ relative to the spatially averaged exchange–correlation potential of each crystal. Each crystal contributes equally to the training loss, irrespective of the number of sampled point pairs.

We then freeze the dynamical network and train a second network to predict two coefficients per crystal for a static correction $c_1\Phi_1 + c_2\Phi_2$. Here $\Phi_1$ is an occupation-weighted energy filter and $\Phi_2$ is a Gaussian momentum filter. All bands and wavevectors share the two coefficients, but the expectation values of the filters vary among electronic states. The correction can thus change the band dispersion while preserving the frequency dependence of the self-energy. We train the second network jointly on residuals in the real-space GW self-energy and quasiparticle energies, with an additional loss on band-edge differences. The projected self-energy enters the energy calculation without a separate loss on its matrix elements (Supplementary Note 1).

Once trained, UniQSENet predicts the self-energy of a new crystal without further fitting. A universal representation of the self-energy, however, does not imply a universal choice of numerical parameters for its projection onto electronic states. For a Kohn–Sham state $\psi_{nk}$, the diagonal matrix element is

$$\Sigma_{nk}(\omega) = \iint \psi_{nk}^{*}(r)\,\Sigma(r,r';\omega)\,\psi_{nk}(r')\,dr\,dr'. \tag{2}$$

The projection depends on the relative phases of the orbital amplitudes. A bonding orbital and its antibonding partner can have identical site populations, yet the contribution from the cross term in equation (2) changes sign. The Bloch phase likewise affects contributions from pairs in different cells.

Both the spatial extent of the kernel and the length scales over which the wavefunctions vary can differ substantially among crystals. To evaluate the six-dimensional integral without material-specific tuning, we develop a low-rank quadrature that adapts to both quantities (Fig. 1d). We use the endpoint coordinate $r$ to resolve the orbitals and the displacement $s = r' - r$ to resolve the nonlocal structure of the kernel.

Fast Fourier transforms (FFTs) yield correlations of orbitals weighted by local fields and encoder features. Using these correlations, we select representative displacements by pivoted Cholesky factorization, giving priority to short separations. At each selected displacement we integrate a separable approximation over the full endpoint grid by FFT and estimate the residual by adaptive sampling. We reuse the quadrature nodes and self-energy evaluations when projecting onto additional states of the same crystal (Methods).

For isolated bands, the quasiparticle energies are obtained by linearizing the quasiparticle equation around the Kohn–Sham eigenvalues $\varepsilon_{nk}$,

$$E_{nk}^{QP} = \varepsilon_{nk} + Z_{nk}\left[\Re\,\Sigma_{nk}(\varepsilon_{nk}) - V_{xc,nk}\right], \tag{3}$$

where $V_{xc,nk}$ is the expectation value of the exchange–correlation potential and

$$Z_{nk} = \left[1 - \left.\frac{\partial \Re\,\Sigma_{nk}(\omega)}{\partial \omega}\right|_{\omega=\varepsilon_{nk}}\right]^{-1} \tag{4}$$

is the quasiparticle renormalization factor. For degenerate bands on a path, we project the self-energy and exchange–correlation potential into the full subspace and impose the symmetries of the wavevector before solving the quasiparticle equation (Methods).

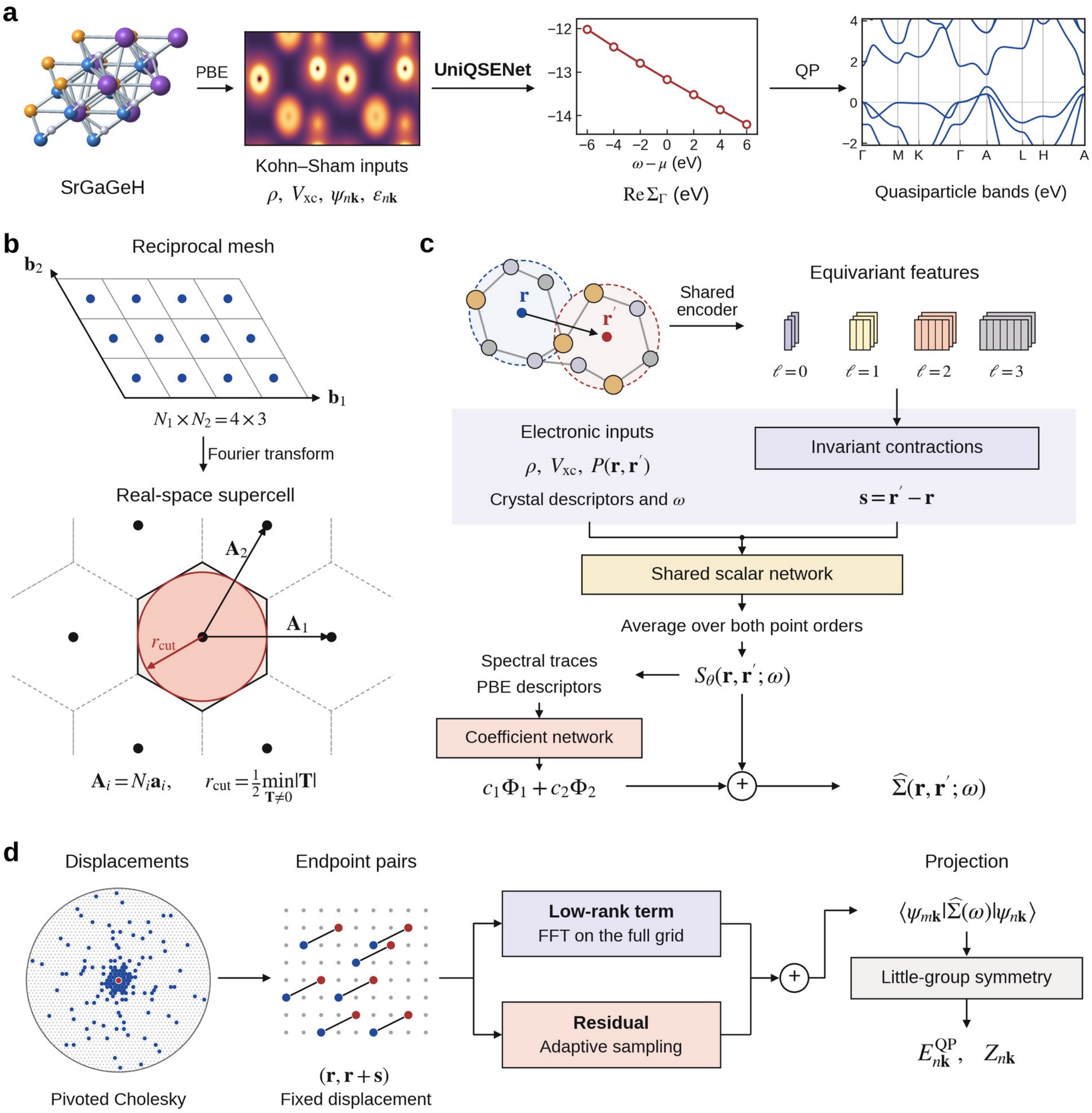

### Fig. 1 | Learning and projecting the dynamical GW self-energy across chemical space

**a,** Overview of the UniQSENet workflow. Starting from Kohn–Sham electronic structure calculations, UniQSENet predicts the dynamical GW self-energy in real space, which is projected onto Kohn–Sham states to obtain quasiparticle band structures. **b,** Crystal-specific cutoff for training data generation. The reciprocal-space mesh defines a real-space supercell. The largest sphere inscribed in its Wigner–Seitz cell sets the cutoff, illustrated in two dimensions. **c,** A shared E(3)-equivariant encoder represents the local atomic environments at two spatial points. The scalar network combines rotationally invariant pair features with electronic inputs, including the occupied one-particle density matrix. Averaging over both endpoint orders enforces exchange symmetry. A second network predicts two coefficients per crystal for a static operator correction $c_1\Phi_1 + c_2\Phi_2$. **d,** Low-rank adaptive quadrature guided by learned representations and electronic wavefunctions. Blue dots mark representative displacements selected by pivoted Cholesky factorization in the basal plane, including opposite vectors. Endpoint pairs are schematic. The separable term is integrated on the full grid by fast Fourier transforms and the residual is sampled adaptively. We impose little-group symmetry within degenerate subspaces before solving the quasiparticle equation. SrGaGeH is used as an illustrative example in **a** and **d**. The seven values of Re $\Sigma$ in **a** are averaged over the highest occupied doublet at $\Gamma$.

### Transferability across chemical space.

To assess whether a single model captures the material dependence of the dynamical GW self-energy, we evaluate UniQSENet without retraining on 1,062 unseen crystals spanning all 64 elements in training.

Figure 2a compares the number of training crystals containing each element with the mean absolute error (MAE) in quasiparticle energies for test crystals containing that element. Despite differences in abundance, the MAE is below 100 meV for 52 of 64 elements. It averages 78.9 meV for 202 main-group crystals and 81.7 meV for 860 crystals containing at least one d-block element.

We test the transferability of the operator itself by comparing the predicted and GW kernels at seven frequencies. Across sampled point pairs, the MAE is $2.94 \times 10^{-5}$ Ha bohr$^{-3}$ (Fig. 2b). We compute the Frobenius error relative to each crystal’s GW kernel (Methods). The median relative error is 1.44% and the 90th percentile is 3.00% (Fig. 2b, inset).

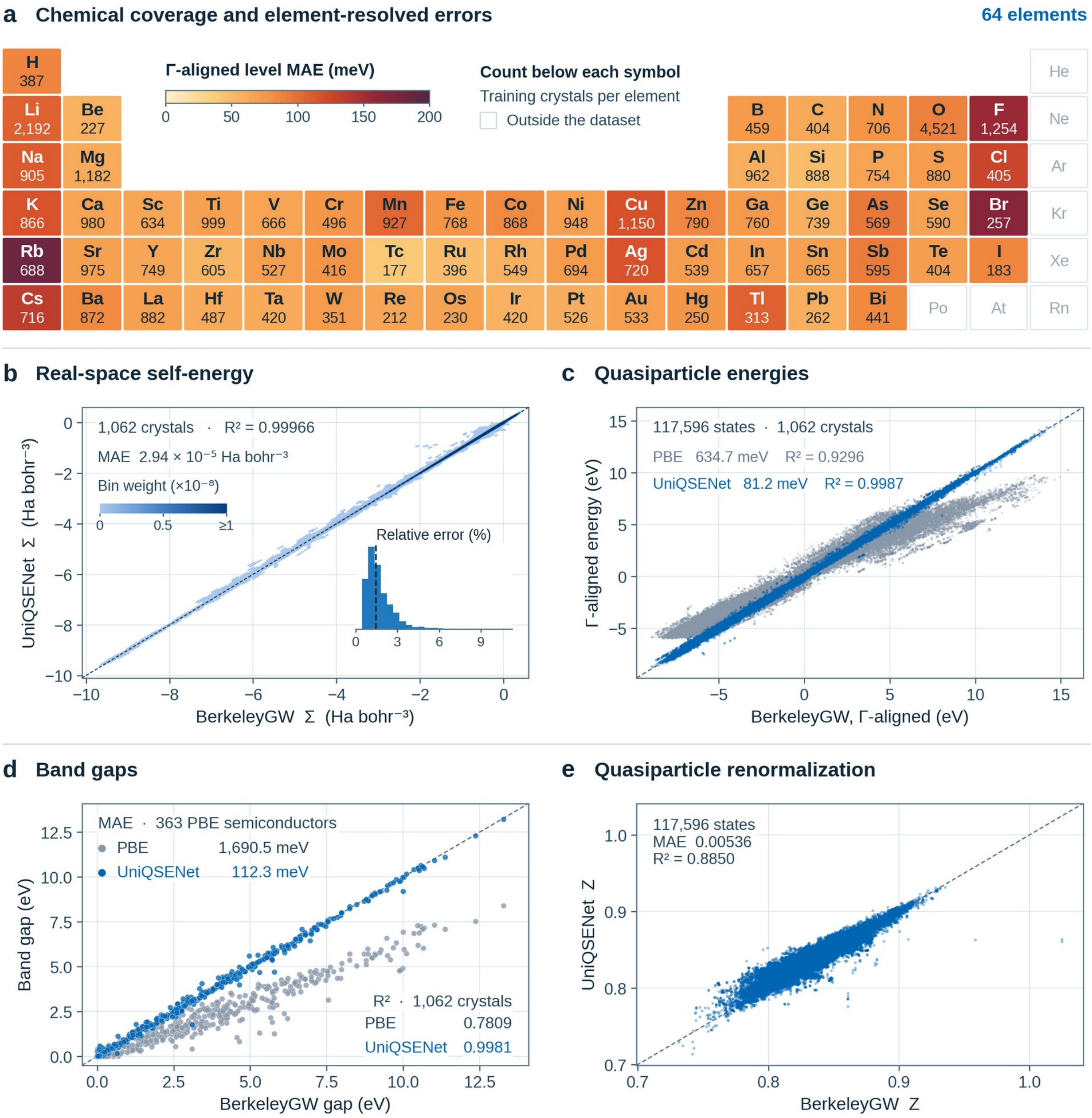

**Fig. 2 | Transferability of the GW self-energy and quasiparticle predictions across chemical space**

**a,** Numbers below the symbols count training crystals containing each element. Colours give the mean absolute error (MAE) in Γ-referenced quasiparticle energies for test crystals containing that element. **b,** Weighted density of real-space self-energy values at seven frequencies. Axes and colour scale are linear, with saturation at a bin weight of $10^{-8}$. The inset shows the distribution of relative Frobenius errors across 1,062 test crystals. **c,** Energies of 117,596 states, referenced separately for each method to the highest level at Γ in the PBE-occupied manifold. **d,** Band gaps on identical meshes. MAEs refer to the 363 PBE semiconductors. The scatter and $R^2$ include all 1,062 crystals. **e,** Renormalization factors $Z_{nk}$ probe the frequency dependence of the projected self-energy. In **b–e**, BerkeleyGW provides the reference and dashed lines denote equality. MAEs and $R^2$ weight crystals equally. $R^2$ uses unbinned data and the line of equality without fitting.

Accurate predictions of individual kernel elements do not guarantee accurate quasiparticle energies. Depending on the spatial distribution and relative phases of a wavefunction, errors in different regions can accumulate or cancel upon projection. We therefore compare predicted and first-principles GW energies at matched wavevectors and band indices. For each method, we reference energies to the highest level at $\Gamma$ in the PBE-occupied manifold and give each crystal equal weight (Methods).

Across 117,596 states in 1,062 crystals, the MAE relative to GW decreases from 634.7 meV for PBE to 81.2 meV for UniQSENet (Fig. 2c). For the 363 crystals classified as semiconductors by PBE, the corresponding band-gap MAEs are 1,690.5 and 112.3 meV (Fig. 2d). Across all 1,062 test crystals, the band-gap $R^2$ increases from 0.7809 to 0.9981.

Beyond energy shifts, the dynamical self-energy gives access to the renormalization factors $Z_{nk}$ through its frequency derivative (equation (4)). The static correction has zero frequency derivative, so these factors directly test the frequency dependence learned by the dynamical network at the Kohn–Sham energies. Across the same 117,596 states, UniQSENet reproduces GW renormalization factors with an MAE of 0.00536 (Fig. 2e). Together, these results show that a single model captures both the material and energy dependence of the GW self-energy across this chemically diverse test set.

## Quasiparticle band dispersions and effective masses.

We next examine how well UniQSENet reproduces band dispersions across materials with distinct electronic structures. For four test crystals, we project the learned operator onto PBE states along high-symmetry paths, reusing the quadrature and static coefficients determined on each crystal’s uniform mesh (Methods). We compare the resulting bands with first-principles GW energies at high-symmetry points (Fig. 3a–d).

UniQSENet preserves the band overlap in metallic $YAgSn_2$ (Fig. 3a). In SrGaGeH, $Sr_2AlSbO_6$ and $GaPO_4$, the gaps along the indicated paths increase from PBE values of 0.29, 1.90 and 4.72 eV to 0.61, 3.44 and 7.71 eV, respectively (Fig. 3b–d). $GaPO_4$ shows the largest increase in the path gap (2.99 eV). For its 28 matched states, the MAE relative to GW falls from 605.3 meV for PBE to 15.6 meV for UniQSENet (Fig. 3d). Across all 115 distinct reference states in the four crystals, the MAE decreases from 405.6 meV for PBE to 26.2 meV for UniQSENet.

A rigid shift of the conduction bands can reproduce a semiconductor’s band gap without changing the dispersion of any individual band. To isolate the part of the GW correction that such shifts cannot capture, we return to the full test set. For PBE and UniQSENet, we subtract the median deviation from GW separately for the occupied and unoccupied states of each crystal. These shifts minimize the sum of absolute residuals within each group. Across 117,596 states, the remaining mean absolute deviation is 251.0 meV for PBE and 41.3 meV for UniQSENet, a sixfold difference (Fig. 3e).

Carrier effective masses provide a sensitive test of the wavevector dependence of quasiparticle corrections because they probe the local curvature of a band near an extremum. Rigid shifts leave this curvature unchanged. We compare principal electron and hole masses at the same PBE band extrema (Fig. 3f). Across 120 principal masses at 40 band edges in 35 test crystals with well-resolved GW curvatures, the median absolute relative error is 4.46%. Small curvature errors can produce large mass errors in flat bands. For example, in $ScCuO_2$, UniQSENet predicts 16.67 $m_0$ for the heaviest electron mass, compared with 3.25 $m_0$ from GW (Supplementary Note 6).

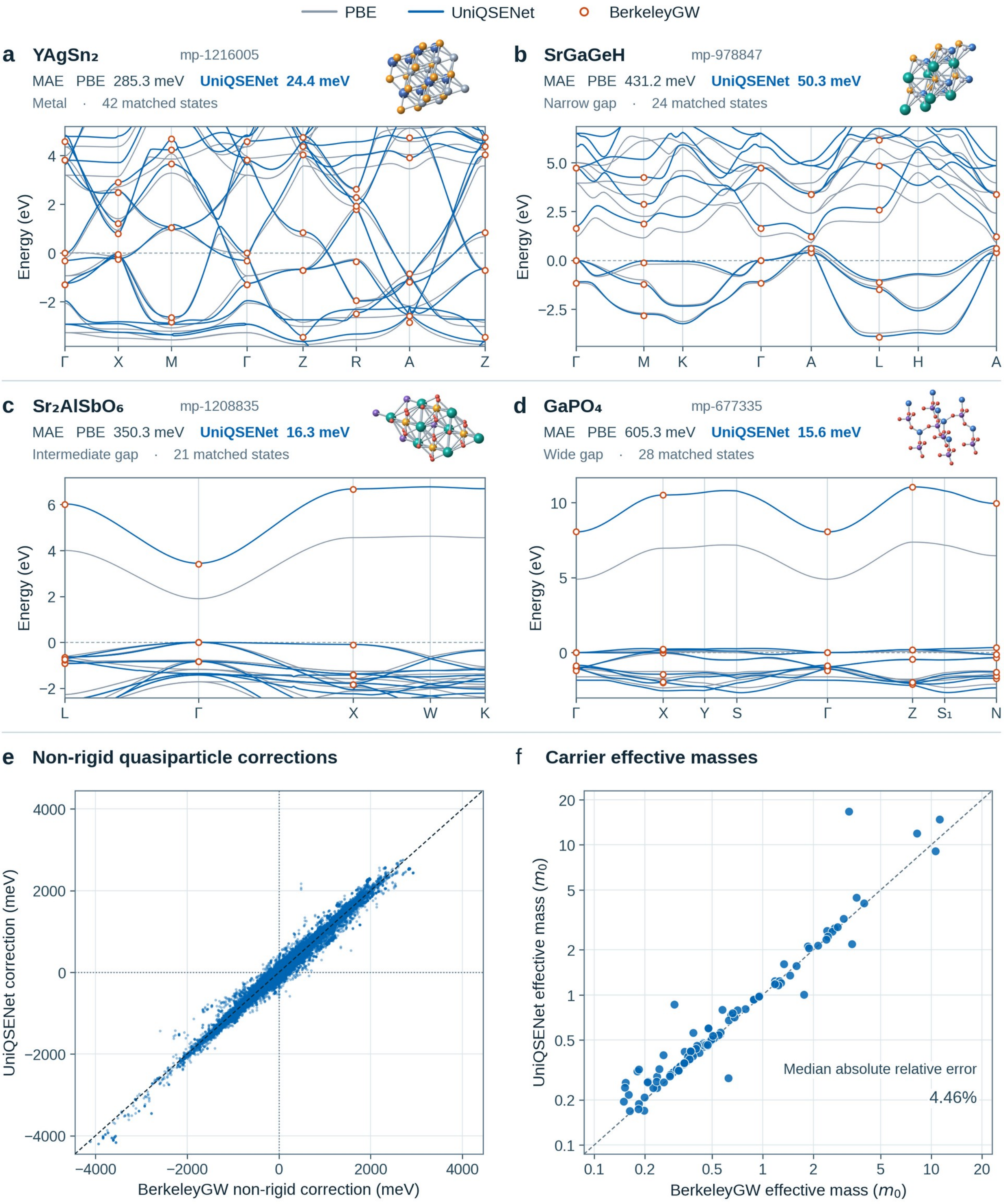

### Fig. 3 | Quasiparticle band dispersions beyond rigid band shifts

**a–d,** Metallic $YAgSn_2$ (**a**) and semiconducting SrGaGeH (**b**), $Sr_2AlSbO_6$ (**c**) and $GaPO_4$ (**d**) in order of increasing PBE gap. Grey and blue lines show PBE and UniQSENet bands, respectively. Wavefunction overlaps connect neighbouring wavevectors. Energies are relative to each method’s highest matched occupied level at Γ. MAEs count each BerkeleyGW state (open orange circles) once. **e,** Non-rigid corrections to PBE across 117,596 states. We subtract the median deviation from GW separately for each method, crystal and occupation group. **f,** Principal electron and hole masses at the same PBE band extrema in 35 test crystals, in units of the free-electron mass $m_0$. Logarithmic axes show 119 positive pairs. The median absolute relative error includes all 120 masses (Supplementary Note 6).

## Quasiparticle bands in crystals beyond the training size range.

Having tested transfer across materials, we next apply UniQSENet without retraining to four crystals with 34–264 atoms per computational cell, compared with at most 20 atoms in training (Fig. 4).

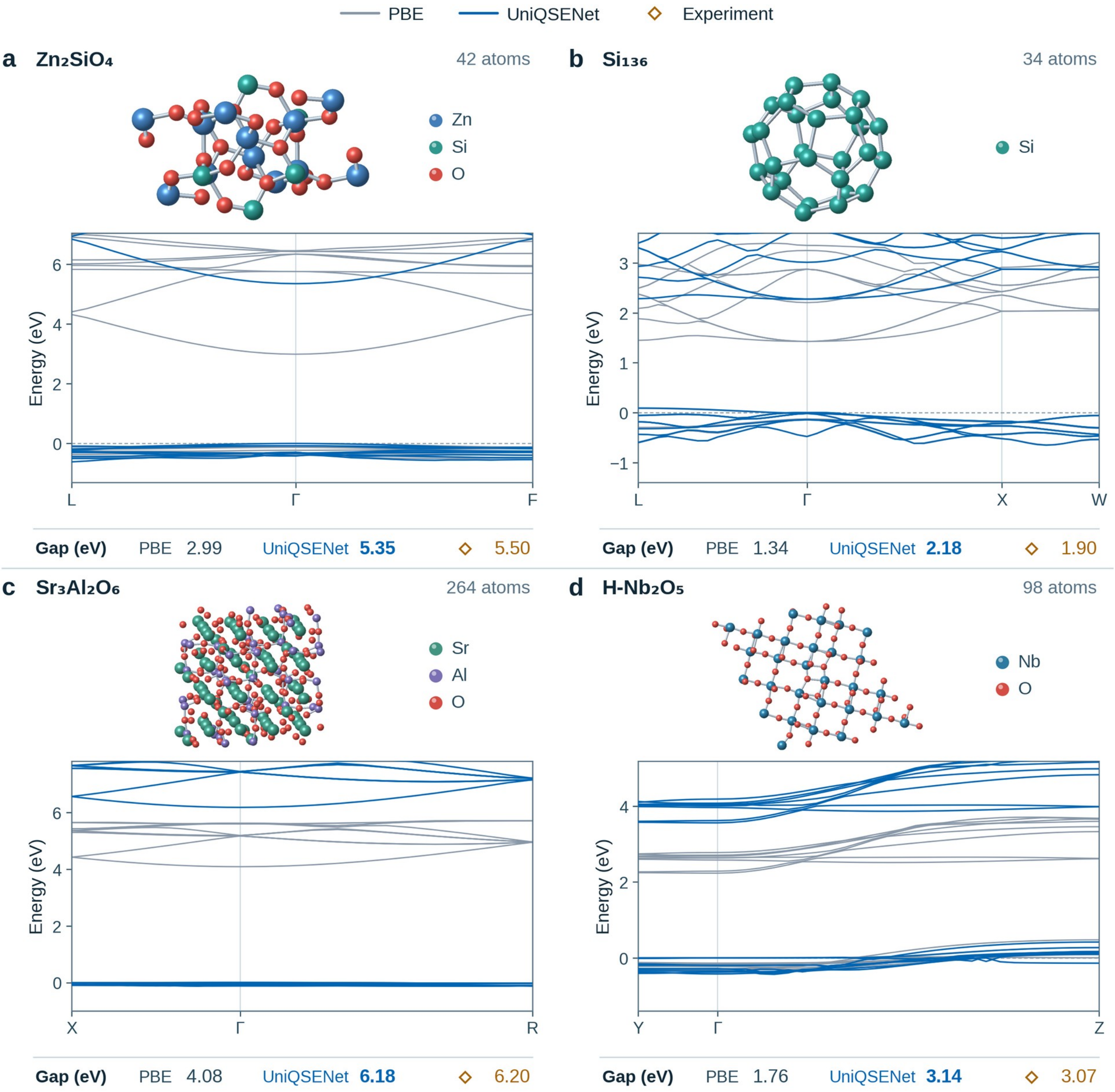

**Fig. 4 | Generalization to complex crystals beyond the training size range**

**a–d,** Willemite $Zn_2SiO_4$ (**a**), empty type-II $Si_{136}$ (**b**), $Sr_3Al_2O_6$ (**c**) and H-$Nb_2O_5$ (**d**) contain 42, 34, 264 and 98 atoms per computational cell, respectively. Structural views show selected motifs. The same model, trained on cells of at most 20 atoms, is used without retraining. Grey and blue lines denote PBE and UniQSENet bands, respectively. Degenerate bands are treated as in Fig. 3a–d. The UniQSENet valence maximum at Γ is aligned to the PBE value, which defines the common energy zero. Values below each panel give path gaps and reported optical energies (orange diamonds) in eV.[33–36] The measurement in **b** is for hydrogen-passivated films.[34]

Figure 4 compares path gaps with optical energies for an open-framework silicon clathrate and three oxides. We selected these examples with knowledge of the measurements.

In willemite $Zn_2SiO_4$, UniQSENet increases the gap from 2.99 to 5.35 eV, close to the measured absorption edge of 5.50 eV.[33] In the empty type-II clathrate $Si_{136}$, the gap increases from 1.34 to 2.18 eV, compared with approximately 1.90 eV for hydrogen-passivated films.[34] In $Sr_3Al_2O_6$, the largest of the four systems with 264 atoms per cell, the predicted gap is 6.18 eV, compared with an experimental estimate of 6.20 eV.[35] In H-$Nb_2O_5$, the predicted gap is 3.14 eV, close to the optical gap of 3.07 eV.[36]

UniQSENet brings the path gap closer to the optical energy in all four cases, reducing the mean absolute deviation from 1.62 eV for PBE to 0.13 eV. Electron–hole interactions, optical selection rules and sample conditions can shift the measured onset relative to the fundamental quasiparticle gap.

## Computational efficiency and scalability.

By learning the self-energy directly, UniQSENet avoids the explicit calculation of the dielectric response and screened Coulomb interaction required in conventional GW. The same features used to predict the self-energy also help determine where to evaluate it. Combined with the target orbitals, they guide the choice of quadrature nodes and allow states to share self-energy evaluations.

For perturbed silicon supercells (2–128 atoms), we time PBE and UniQSENet separately on one V100 (Fig. 5a). At 128 atoms, PBE takes 397.04 s. UniQSENet takes 54.72 s for four states at Γ, or 12.1% of the combined time (Methods). HSE06[37] and $G_0W_0$ use different workloads and CPU hardware.

Across 1,062 test crystals, the median time for the UniQSENet step at Γ is 27.86 s, compared with 29.99 s for PBE (Fig. 5b). The respective 90th percentiles are 70.72 and 74.51 s. For the four crystals in Fig. 3a–d, projecting the precomputed operator onto PBE states takes 30.2–134.4 s per band path on one V100 (Supplementary Note 3).

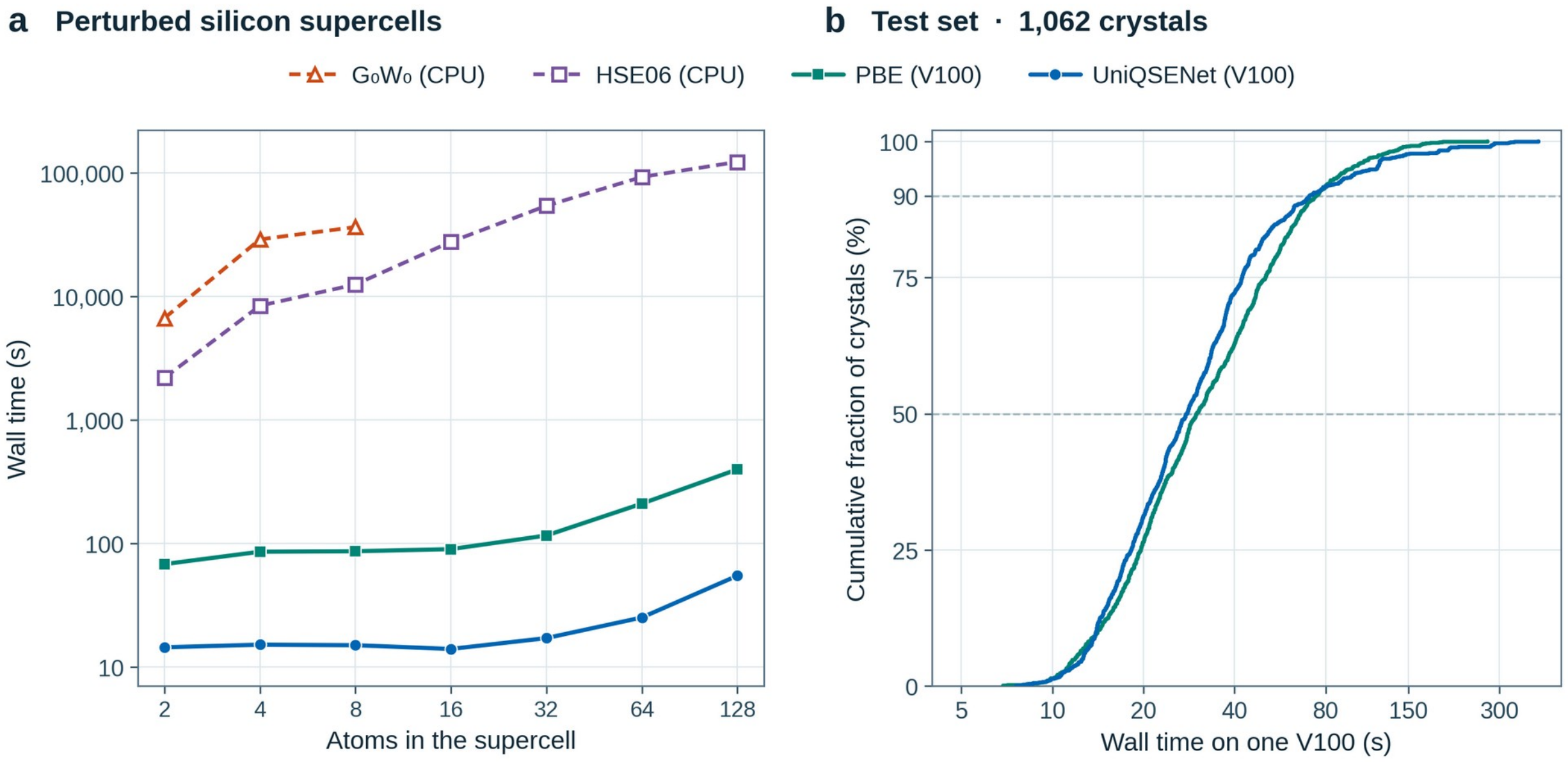

**Fig. 5 | Computational efficiency and scalability of UniQSENet**

**a,** Wall times for perturbed silicon supercells with 2–128 atoms. PBE and UniQSENet are timed separately on one NVIDIA V100 GPU. Given prepared PBE inputs, UniQSENet evaluates four states at Γ. Dashed curves show HSE06 and $G_0W_0$ calculations with different workloads on 32–128 CPU processes. **b,** Cumulative distributions of wall times for 1,062 test crystals on one V100. PBE includes self-consistency on the original mesh and diagonalization at Γ. With the model loaded and inputs prepared, UniQSENet timings include descriptor evaluation, low-rank integration, projection and energy evaluation at Γ. Horizontal guides mark the median and 90th percentile.

## Screening for semiconductors overlooked by semilocal DFT.

Semilocal DFT can produce an artificial overlap between the valence and conduction bands.[14–16,38] A search restricted to positive PBE gaps would exclude such materials. The cost of conventional GW makes it difficult to reassess them across chemical space.

We use UniQSENet to revisit 24,396 crystals classified as metals in the Materials Project[31] whose SG15-PBE bands overlap or touch. We quantify overlap and gap opening using the signed gap

$$E_g^s = \min_k E_{N+1,k} - \max_k E_{N,k}, \tag{5}$$

where N is the number of occupied bands at insulating filling. At each wavevector we sort the bands separately for each method. A negative value indicates overlap and a positive value a gap.

For PBE overlaps up to 1 eV, 200 candidates have UniQSENet gaps of 0.102–1.528 eV on full meshes, above the 0.10 eV threshold (Fig. 6a). Some were included in training (Supplementary Note 4).

To test these predictions, we perform independent $G_0W_0$ calculations for 47 candidates excluded from training. The bands remain separated at the predicted band-edge wavevectors in 44 cases (Supplementary Fig. S2). These calculations do not rule out band overlap elsewhere in the Brillouin zone.

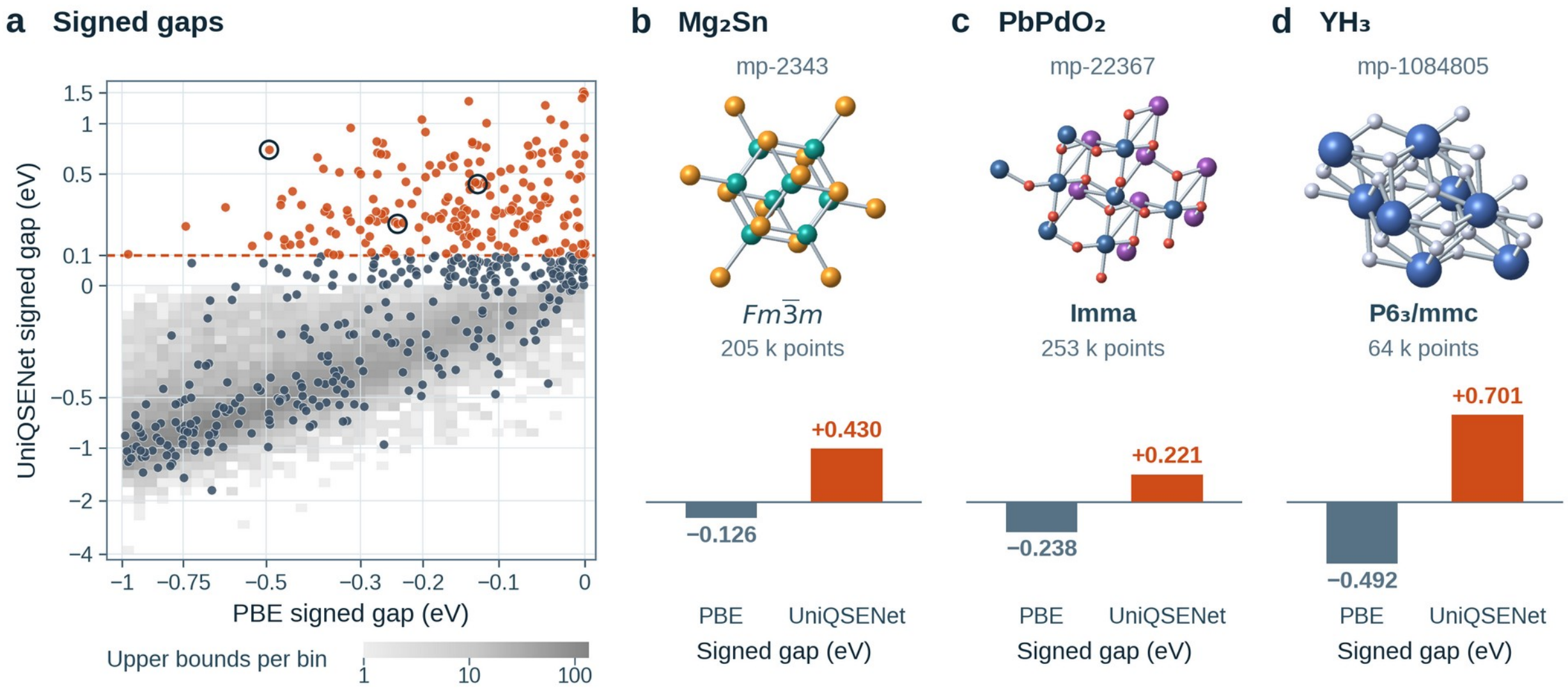

**Fig. 6 | High-throughput identification of candidate semiconductors overlooked by semilocal DFT**

**a,** Signed band gaps for materials classified as metals in the Materials Project. Negative values indicate band overlap and positive values indicate separation. Of 500 crystals evaluated on full meshes, 200 have predicted gaps of at least 0.10 eV (orange) and 300 fall below this threshold (blue-grey). The dashed line marks the threshold. Grey shading shows counts per bin for 14,226 additional crystals with negative upper bounds on the predicted gap (Supplementary Note 4). Both axes use an inverse hyperbolic sine scale. **b–d,** Structures and signed gaps of the circled candidates. For cubic $Mg_2Sn$ (**b**), orthorhombic $PbPdO_2$ (**c**) and hexagonal $YH_3$ (**d**), PBE overlaps of 0.126, 0.238 and 0.492 eV become predicted gaps of 0.430, 0.221 and 0.701 eV, respectively. Counts below the space groups refer to irreducible wavevectors.

In cubic $Mg_2Sn$ (Fig. 6b), the signed gap changes from −0.126 to +0.430 eV. Shi and Kioupakis also obtained a positive GW gap after shifting PBE conduction bands to correct the starting occupations.[39] In orthorhombic $PbPdO_2$ (Fig. 6c), the gap changes from −0.238 to +0.221 eV. Lamontagne et al. measured a room-temperature Seebeck coefficient of 215 $\mu V\ K^{-1}$ and described undoped $PbPdO_2$ as a semiconductor,[40] whereas Chen et al. inferred a gapless spectrum from X-ray photoemission and absorption.[41] In ideal hexagonal $YH_3$ (Fig. 6d), a PBE overlap of 0.492 eV becomes a predicted gap of 0.701 eV. Self-consistent GW likewise removed the overlap found with the local density approximation for this $LaF_3$-type structure.[42] The screen thus includes candidates with substantial PBE overlap.

## Discussion

The predictive accuracy of a universal electronic structure model is ultimately constrained by the level of theory it learns to reproduce. By learning the dynamical GW self-energy across chemical space, UniQSENet extends universal electronic structure modelling beyond the accuracy of semilocal DFT. A key feature of this approach is the separation of operator learning from state-specific projection. The material dependence of the self-energy is learned from atomic environments and electronic information, while the wavefunctions of each target crystal determine how the operator acts on individual electronic states. This separation allows a single learned operator to describe quasiparticle corrections that vary substantially among states, even within the same material. The renormalization factors probe the frequency dependence of the projected self-energy, whereas carrier effective masses probe the local curvature of the quasiparticle dispersion. The agreement with GW for both quantities illustrates the ability of a single model to capture distinct aspects of quasiparticle electronic structure without requiring a separate model for each observable.

An additional insight is that the representations acquired in learning a quantum operator can also guide its efficient numerical evaluation. In UniQSENet, the learned representations, combined with electronic wavefunctions, reveal spatial correlations that can be exploited to reduce the dimensionality of the numerical integration. The resulting quadrature can be reused across electronic states of the same crystal. This connection between operator learning and numerical integration suggests a broader opportunity to exploit the internal representations of machine-learning models in the development of efficient algorithms for quantum mechanical calculations.

The combination of chemical transferability and computational scalability makes it possible to extend quasiparticle calculations to both large, structurally complex systems and extensive materials libraries. This capability has important implications for materials discovery. In conventional hierarchical screening, a semiconductor incorrectly classified as a metal at the initial DFT stage may never reach the higher-accuracy calculation that could reveal its semiconducting character. The identification of candidate semiconductors overlooked by semilocal DFT illustrates how incorporating many-body corrections at the earliest stages of screening can expand the range of materials accessible to discovery.

The present model inherits the approximations of its $G_0W_0$@PBE reference calculations, including their dependence on the underlying Kohn–Sham starting point. Its applicability to strongly correlated materials and chemical environments poorly represented in the training data remains to be established. The pretrained model could be further adapted to specific material families using smaller datasets of more tightly converged GW calculations. Extending the framework to self-consistent GW would require learning how the self-energy responds to changes in electronic states, occupations and screening. The ability to transfer a single dynamical self-energy model across chemical compositions, crystal structures and system sizes, while retaining access to multiple electronic observables, establishes a route towards foundation models for many-body electronic structure. Such models could ultimately make many-body electronic structure calculations as broadly accessible to materials research as density functional theory is today.

# Methods

## Electronic structure and reference self-energies

We used Quantum ESPRESSO[43,44] with PBE and SG15 optimized norm-conserving pseudopotentials.[45] We evaluated the real part of the one-shot GW self-energy with BerkeleyGW[46] at seven energies spaced by 2 eV from $\mu - 6$ eV to $\mu + 6$ eV. Here $\mu$ denotes the PBE midgap energy for semiconductors and the mean-field Fermi energy for metals. Fourier transformation over reciprocal vectors and external wavevectors gave the two-point kernel. Supplementary Note 1 gives the numerical settings and dataset split.

## Equivariant representation and learning

We represent each element by a learned function of periodic-table properties plus an element-specific residual. Within each atomic neighbourhood, radial networks supply the coefficients of spherical harmonics of degree 0–3. We sum these contributions over periodic images inside the cutoff. The neighbourhood of an endpoint is encoded once and reused for every partner and frequency.

We contract the two sets of angular features with each other and project each onto the direction joining the endpoints. The network combines these rotational invariants with the pair distance, charge density and exchange–correlation potential at each endpoint, the real part of the occupied density matrix per spin, crystal descriptors and frequency. A shared network evaluates coincident and distinct pairs. We average the two endpoint orders.

We trained the dynamical network with AdamW,[47] giving each crystal equal weight and penalizing errors in both the self-energy and its variation with frequency. We then froze the network and learned two coefficients per crystal for a frequency-independent correction. Supplementary Note 1 describes the two operators, the training objectives and the selection of model parameters.

## Low-rank adaptive integration of the two-point kernel

We choose the FFT grid to resolve the Kohn–Sham orbitals without aliasing and evaluate the coincident contribution on the entire grid. We group opposite displacements, retaining the Bloch phase. FFT correlations of the orbitals weighted by local fields and encoder features describe how each displacement contributes to the projection. A pivoted Cholesky factorization selects representative displacements, giving priority to short separations.

At each selected displacement, we integrate a separable approximation over the full grid by FFT and estimate the residual by adaptive sampling of the endpoints. We reuse the quadrature for additional states of the same crystal. Supplementary Note 1 gives the grid construction, displacement weights and sampling parameters.

## State projection and quasiparticle energies

For an isolated, normalized Kohn–Sham orbital with eigenvalue $\varepsilon_{nk}$, we linearize the diagonal quasiparticle equation about that eigenvalue (equations (2)–(4)). We linearly interpolate the projected self-energy and use the slope of the same interval, taking the interval on the right at interior knots. We do not extrapolate outside the seven-frequency window. The exchange–correlation potential $V_{xc}$ is subtracted because it is already included in $\varepsilon_{nk}$.

For the band paths we evaluate the full matrices in each degenerate subspace. We symmetrize them under the little group of the wavevector and solve the linearized generalized eigenvalue problem (Supplementary Note 2). The uniform-mesh comparisons in Figs. 2 and 3e retain diagonal matrix elements in the orbital basis of the first-principles GW calculations.

### Reference self-energy and error measures

Our reference calculations omit the static remainder correction to the Coulomb-hole sum described by Deslippe et al.[48] For Fig. 2b we sample the kernel at coincident and distinct points and restore the population weight of each distance bin. The relative Frobenius error is the norm of the difference divided by the norm of the reference kernel, with both norms evaluated over all seven frequencies (Supplementary Note 1).

### Energy references and comparison sets

We match the first-principles GW results by wavevector, band index and mean-field energy. We define the occupied manifold at $\Gamma$ from the PBE occupations and subtract the highest energy in that manifold for each method separately. For Fig. 4 we align the predicted valence maximum at $\Gamma$ to the PBE value and set this common reference to zero. The group medians in Fig. 3e remove any dependence on the energy zero.

We first average absolute errors within each crystal and then average over crystals. For each element we average over the crystals containing it. We classify a crystal as containing a d-block element if any constituent belongs to groups 3–12. We sort the bands at each wavevector and take the positive part of the signed separation in equation (5) for even fillings. Odd electron counts give zero gap under spin-degenerate filling. For Fig. 2b–e we compute $R^2$ relative to the line of equality, giving equal weight to each crystal (Supplementary Note 2).

### Band paths and optical comparisons

We chose four ternary or quaternary test crystals spanning distinct PBE gaps and lattice types. We recomputed their Kohn–Sham wavefunctions along the paths in Fig. 3 and reused the quadrature and coefficients determined on each crystal’s uniform mesh. We connect neighbouring wavevectors by the overlaps of the periodic parts of the PBE orbitals. We retain the original band indices for comparison with GW at high-symmetry points. Each marked state enters the example MAE once. For Fig. 4 we report the difference between the lowest conduction and highest valence energies on the indicated path. Supplementary Note 2 gives the matching and sample details.

### Computational timings

We timed PBE self-consistency on the original mesh and subsequent non-self-consistent diagonalization at $\Gamma$. We separately timed a synchronized UniQSENet-v1.0 call with the model loaded and inputs prepared. The model time includes descriptor evaluation, low-rank integration, projection and energy readout. Both measurements exclude wavefunction conversion, export, model loading and input preparation. Only for timing do we systematically restrict the model input to $\Gamma$ (Supplementary Note 3).

### Screening nominal metals

For three-dimensional crystals with even electron counts and no reported magnetism, we screened signed SG15-PBE gaps from −1 to 0 eV. We required a UniQSENet gap of at least 0.10 eV on the full mesh (Supplementary Note 4).

## Acknowledgements

We acknowledge funding from the National Natural Science Foundation of China (12474222), the National Key Research and Development Program of China (2022YFA1404603), and Quantum Science and Technology-National Science and Technology Major Project (No. 2024ZD0300102).

## References

1. Hohenberg, P. & Kohn, W. Inhomogeneous electron gas. *Phys. Rev.* **136**, B864–B871 (1964).
2. Kohn, W. & Sham, L. J. Self-consistent equations including exchange and correlation effects. *Phys. Rev.* **140**, A1133–A1138 (1965).
3. Kohn, W. Density functional and density matrix method scaling linearly with the number of atoms. *Phys. Rev. Lett.* **76**, 3168–3171 (1996).

4. Prodan, E. & Kohn, W. Nearsightedness of electronic matter. *Proc. Natl Acad. Sci. USA* **102**, 11635–11638 (2005).
5. Li, H. et al. Deep-learning density functional theory Hamiltonian for efficient ab initio electronic-structure calculation. *Nat. Comput. Sci.* **2**, 367–377 (2022).
6. Gong, X. et al. General framework for E(3)-equivariant neural network representation of density functional theory Hamiltonian. *Nat. Commun.* **14**, 2848 (2023).
7. Zhong, Y., Yu, H., Su, M., Gong, X. & Xiang, H. Transferable equivariant graph neural networks for the Hamiltonians of molecules and solids. *npj Comput. Mater.* **9**, 182 (2023).
8. Zhong, Y., Yu, H., Yang, J., Guo, X., Xiang, H. & Gong, X. Universal machine learning Kohn–Sham Hamiltonian for materials. *Chin. Phys. Lett.* **41**, 077103 (2024).
9. Li, X. et al. Efficient equivariant framework for universal charge density prediction. *Nat. Mach. Intell.* **8**, 1745–1755 (2026).
10. Wang, Y. et al. Universal Hamiltonian learning with rotational and basis equivariance. Preprint at arXiv:2401.17015v2 (2026).
11. Yu, H. et al. U-HamGNN: a universal model for magnetic Hamiltonians conditioned on spin and Hubbard U. Preprint at arXiv:2611.20035 (2026).
12. Perdew, J. P. & Levy, M. Physical content of the exact Kohn–Sham orbital energies: Band gaps and derivative discontinuities. *Phys. Rev. Lett.* **51**, 1884–1887 (1983).
13. Sham, L. J. & Schlüter, M. Density-functional theory of the energy gap. *Phys. Rev. Lett.* **51**, 1888–1891 (1983).
14. Borlido, P. et al. Large-scale benchmark of exchange–correlation functionals for the determination of electronic band gaps of solids. *J. Chem. Theory Comput.* **15**, 5069–5079 (2019).
15. Kim, Y.-S., Hummer, K. & Kresse, G. Accurate band structures and effective masses for InP, InAs, and InSb using hybrid functionals. *Phys. Rev. B* **80**, 035203 (2009).
16. Kim, S. et al. A band-gap database for semiconducting inorganic materials calculated with hybrid functional. *Sci. Data* **7**, 387 (2020).
17. Hedin, L. New method for calculating the one-particle Green’s function with application to the electron-gas problem. *Phys. Rev.* **139**, A796–A823 (1965).
18. Hybertsen, M. S. & Louie, S. G. Electron correlation in semiconductors and insulators: Band gaps and quasiparticle energies. *Phys. Rev. B* **34**, 5390–5413 (1986).
19. Golze, D., Dvorak, M. & Rinke, P. The GW compendium: A practical guide to theoretical photoemission spectroscopy. *Front. Chem.* **7**, 377 (2019).
20. Knøsgaard, N. R. & Thygesen, K. S. Representing individual electronic states for machine learning GW band structures of 2D materials. *Nat. Commun.* **13**, 468 (2022).
21. Hou, B., Wu, J. & Qiu, D. Y. Unsupervised representation learning of Kohn–Sham states and consequences for downstream predictions of many-body effects. *Nat. Commun.* **15**, 9481 (2024).
22. Zhang, F., Gao, W., Zhao, J., Chelikowsky, J. R. & Song, F. mlGW: a machine-learning framework for accurate and scalable GW quasiparticle calculations. Preprint at arXiv:2611.38439 (2026).
23. Gong, X. et al. Deep learning GW quasiparticle Hamiltonians for many-body excited-state electronic structure at scale. Preprint at arXiv:2609.36962 (2026).
24. Zhang, C., Xu, X., Hou, B. & Qiu, D. Y. U(1) gauge-equivariant representation learning of Bloch states. Preprint at arXiv:2609.30845 (2026).
25. Xu, X., Hou, B., Zhang, C. & Qiu, D. Y. Machine learning the GW self-energy operator for real materials. Preprint at arXiv:2611.20247 (2026).
26. Wang, S.-Y., Gong, X.-G. & Yang, J.-H. Quasiparticle electronic structure in large complex solids from learned real-space dynamical GW self-energies. Preprint at arXiv:2612.06902 (2026).
27. Schindlmayr, A. Decay properties of the one-particle Green function in real space and imaginary time. *Phys. Rev. B* **62**, 12573–12576 (2000).
28. Zein, N. E., Savrasov, S. Y. & Kotliar, G. Local self-energy approach for electronic structure calculations. *Phys. Rev. Lett.* **96**, 226403 (2006).
29. Naik, M. H. & Jain, M. Substrate screening effects on the quasiparticle band gap and defect charge transition levels in $MoS_2$. *Phys. Rev. Mater.* **2**, 084002 (2018).
30. Xie, T., Fu, X., Ganea, O.-E., Barzilay, R. & Jaakkola, T. Crystal diffusion variational autoencoder for periodic material generation. Proc. Int. Conf. Learn. Represent. (2022).
31. Jain, A. et al. Commentary: The Materials Project: A materials genome approach to accelerating materials innovation. *APL Mater.* **1**, 011002 (2013).
32. Perdew, J. P., Burke, K. & Ernzerhof, M. Generalized gradient approximation made simple. *Phys. Rev. Lett.* **77**, 3865–3868 (1996).
33. Dai, R. et al. Tunnel-structured willemite $Zn_2SiO_4$: electronic structure, elastic, and thermal properties. *J. Adv. Ceram.* **11**, 1249–1262 (2022).

**34.** Liu, Y. et al. Photoluminescence study of hydrogen-passivated type-II silicon clathrate films. *Phys. Rev. B* **113**, 115201 (2026).

**35.** Dutczak, D., Jüstel, T., Ronda, C. & Meijerink, A. $Eu^{2+}$ luminescence in strontium aluminates. *Phys. Chem. Chem. Phys.* **17**, 15236–15249 (2015).

**36.** Khan, W. et al. Theoretical and experimental study on the optoelectronic properties of $Nb_3O_7(OH)$ and $Nb_2O_5$ photoelectrodes. *J. Phys. Chem. C* **120**, 23329–23338 (2016).

**37.** Krukau, A. V., Vydrov, O. A., Izmaylov, A. F. & Scuseria, G. E. Influence of the exchange screening parameter on the performance of screened hybrid functionals. *J. Chem. Phys.* **125**, 224106 (2006).

**38.** Malyi, O. I. & Zunger, A. False metals, real insulators, and degenerate gapped metals. *Appl. Phys. Rev.* **7**, 041310 (2020).

39. Shi, G. & Kioupakis, E. Relativistic quasiparticle band structures of $Mg_2Si$, $Mg_2Ge$, and $Mg_2Sn$: Consistent parameterization and prediction of Seebeck coefficients. J. Appl. Phys. 123, 085114 (2018).

40. Lamontagne, L. K. et al. High thermopower with metallic conductivity in p-type Li-substituted $PbPdO_2$. Chem. Mater. 28, 3367–3373 (2016).

41. Chen, S. W. et al. Gapless band structure of $PbPdO_2$: A combined first principles calculation and experimental study. Appl. Phys. Lett. 99, 012103 (2011).

42. van Gelderen, P., Bobbert, P. A., Kelly, P. J., Brocks, G. & Tolboom, R. Parameter-free calculation of single-particle electronic excitations in $YH_3$. Phys. Rev. B 66, 075104 (2002).

**43.** Giannozzi, P. et al. QUANTUM ESPRESSO: a modular and open-source software project for quantum simulations of materials. *J. Phys.: Condens. Matter* **21**, 395502 (2009).

**44.** Giannozzi, P. et al. Advanced capabilities for materials modelling with Quantum ESPRESSO. *J. Phys.: Condens. Matter* **29**, 465901 (2017).

**45.** Schlipf, M. & Gygi, F. Optimization algorithm for the generation of ONCV pseudopotentials. *Comput. Phys. Commun.* **196**, 36–44 (2015).

**46.** Deslippe, J. et al. BerkeleyGW: A massively parallel computer package for the calculation of the quasiparticle and optical properties of materials and nanostructures. *Comput. Phys. Commun.* **183**, 1269–1289 (2012).

**47.** Loshchilov, I. & Hutter, F. Decoupled weight decay regularization. Proc. Int. Conf. Learn. Represent. (2019).

**48.** Deslippe, J., Samsonidze, G., Jain, M., Cohen, M. L. & Louie, S. G. Coulomb-hole summations and energies for GW calculations with limited number of empty orbitals: A modified static remainder approach. *Phys. Rev. B* **87**, 165124 (2013).